\documentclass[11pt]{article}

\usepackage[preprint]{acl}

\usepackage{times}
\usepackage{latexsym}
\usepackage[T1]{fontenc}
\usepackage[utf8]{inputenc}
\usepackage{microtype}
\IfFileExists{inconsolata.sty}{\usepackage{inconsolata}}{}
\usepackage{graphicx}
\usepackage{placeins}
\usepackage{amsmath}
\usepackage{amssymb}
\usepackage{booktabs}
\usepackage{multirow}
\usepackage{array}
\usepackage{xcolor}
\usepackage{enumitem}
\usepackage{pifont}
\usepackage{tikz}
\usepackage{dsfont}
\usetikzlibrary{arrows.meta, positioning, calc, fit, backgrounds}

\newcommand{\maxsim}{\textsc{MaxSim}}
\newcommand{\method}{\textsc{Sage-I}}
\newcommand{\sage}{\textsc{Sage}}
\newcommand{\stopk}{\textsc{S-Top-K}}
\newcommand{\sgroup}{\textsc{S-Group}}
\newcommand{\sxr}{\textsc{S-Xr}}
\newcommand{\sxp}{\textsc{S-Xp}}
\newcommand{\agc}{\textsc{Agc}}
\newcommand{\sap}{\textsc{Sap}}
\newcommand{\ptm}{\textsc{PtM}}
\newcommand{\intcorpus}{internal}
\newcommand{\gpen}{\emph{Geometry Penalty}}
\newcommand{\best}[1]{\textbf{#1}}
\newcommand{\yes}{\checkmark}
\newcommand{\no}{\ding{55}}

\definecolor{pbBlue}{HTML}{1E88E5}\definecolor{pbBlueFill}{HTML}{E8F3FD}
\definecolor{pbBar}{HTML}{A9D2F7}\definecolor{pbBarEdge}{HTML}{5AA7EA}
\definecolor{pbRed}{HTML}{E06666}\definecolor{pbRedFill}{HTML}{FDEDEC}
\definecolor{pbWeight}{HTML}{F08A84}
\definecolor{pbGreen}{HTML}{2E9E48}\definecolor{pbGreenFill}{HTML}{EAF6EC}
\definecolor{pbGreenBar}{HTML}{7CC98E}
\definecolor{pbOrange}{HTML}{F57C00}\definecolor{pbYellow}{HTML}{FFC23D}

\tikzset{
  pics/snow/.style={code={
    \foreach \a in {0,60,120}{\draw[pbBlue,line width=0.75pt,line cap=round](\a:-#1)--(\a:#1);}
    \foreach \a in {0,60,...,300}{
      \draw[pbBlue,line width=0.55pt,line cap=round](\a:0.58*#1)--++(\a+42:0.30*#1);
      \draw[pbBlue,line width=0.55pt,line cap=round](\a:0.58*#1)--++(\a-42:0.30*#1);}}},
  pics/flame/.style={code={
    \begin{scope}[scale=#1]
    \fill[pbOrange](0,-0.62) .. controls (-0.46,-0.62) and (-0.55,-0.10) .. (-0.30,0.18)
      .. controls (-0.20,0.30) and (-0.16,0.42) .. (-0.12,0.60)
      .. controls (0.02,0.46) and (0.08,0.36) .. (0.16,0.30)
      .. controls (0.30,0.40) and (0.34,0.56) .. (0.32,0.70)
      .. controls (0.58,0.40) and (0.54,-0.08) .. (0.40,-0.30)
      .. controls (0.30,-0.52) and (0.16,-0.62) .. (0,-0.62) -- cycle;
    \fill[pbYellow](0,-0.52) .. controls (-0.22,-0.52) and (-0.26,-0.22) .. (-0.12,-0.04)
      .. controls (-0.06,0.04) and (-0.04,0.12) .. (-0.02,0.22)
      .. controls (0.06,0.12) and (0.18,0.04) .. (0.20,-0.12)
      .. controls (0.22,-0.34) and (0.12,-0.52) .. (0,-0.52) -- cycle;
    \end{scope}}},
  pics/gear/.style={code={
    \begin{scope}[scale=#1]
    \fill[pbGreen](0,0) circle (0.62);
    \foreach \a in {0,45,...,315}{\fill[pbGreen,rotate=\a](-0.17,0.52) rectangle (0.17,0.92);}
    \fill[white](0,0) circle (0.26);
    \end{scope}}},
  pics/doc/.style={code={
    \draw[line width=0.8pt,line join=round,black!80](0,0)--(0,0.82)--(0.42,0.82)--(0.60,0.64)--(0.60,0)--cycle;
    \draw[line width=0.6pt,black!80](0.42,0.82)--(0.42,0.64)--(0.60,0.64);
    \foreach \y/\l in {0.50/0.36,0.36/0.36,0.22/0.24}{\draw[line width=0.6pt,black!80](0.12,\y)--++(\l,0);}}},
  vbar/.style={draw=pbBarEdge,fill=pbBar,rounded corners=0.6pt,line width=0.35pt},
  gbar/.style={draw=pbGreen!70,fill=pbGreenBar,rounded corners=0.6pt,line width=0.35pt},
  wbar/.style={fill=pbWeight,rounded corners=0.5pt},
  pbarrow/.style={-{Latex[length=3.2pt,width=2.6pt]},line width=0.6pt,black!75},
  pblab/.style={font=\scriptsize,align=center,black!85,inner sep=1pt},
  opbox/.style={draw=pbGreen!80,fill=white,rounded corners=1.2pt,line width=0.45pt,
                minimum height=0.44cm,inner xsep=0.8pt,font=\fontsize{6.2}{7}\selectfont}
}
\newcommand{\vstack}[2]{%
  \foreach \y in {0.78,0.56,0.34,0.12}{\draw[vbar](#1-#2/2,\y-0.065) rectangle (#1+#2/2,\y+0.065);}
  \node[font=\scriptsize] at (#1,-0.12) {$\vdots$};
  \foreach \y in {-0.42,-0.64,-0.86}{\draw[vbar](#1-#2/2,\y-0.065) rectangle (#1+#2/2,\y+0.065);}}

\title{\method{}: Salience-Aware, Geometry-Free Compression of\\Multi-Vector Document Indexes}

\author{Souhil Ouchene \\
  DAVID, UVSQ, France \\
  \texttt{souhil.ouchene@outlook.com} \\\And
    Bilal Faye \\
  DAVID, UVSQ, France \\
  \texttt{bilal.faye@uvsq.fr} \\\And
  Mustapha Lebbah \\
  DAVID, UVSQ, France \\
  \texttt{mustapha.lebbah@uvsq.fr} \\\AND
  Hanane Azzag \\
  LIPN, Université Sorbonne Paris Nord, France \\
  \texttt{azzag@univ-paris13.fr} \\\And
  Selma Khebbache\\
  Safran Aircraft Engines, France \\
    \texttt{selma.khebbache@safrangroup.com}}

\begin{document}
\maketitle
\begin{abstract}
Late-interaction vision-language retrievers such as ColPali achieve strong visual document retrieval by representing each page with hundreds of patch-level vectors. This fine-grained representation, however, makes indexing and query-time scoring substantially more expensive, while existing compression methods often rely on backbone fine-tuning or attention-based proxies that are not directly aligned with the retrieval objective.
We present \method{}, a post-hoc, query-agnostic framework for compressing late-interaction document indexes. \method{} consists of two modular components. First, a lightweight salience head is trained on a frozen backbone to predict patch importance distilled from \maxsim{} attribution, directly targeting the retrieval operation used at inference time. Second, a family of budgeted selection operators uses these salience scores while varying only in how much page geometry they exploit, from local spatial constraints to no geometric information.
Across ViDoRe v2 and JinaVDR, \method{} reduces pages to a small fixed budget while preserving most of the uncompressed retrieval quality. With 64 vectors per page, our geometry-free operator \sage{} retains 96.6\% of the uncompressed nDCG@5, compared with 95\% for \agc{}, while requiring no backbone fine-tuning. This reduces index size from 4575 to 256\,KB per page ($\times17.9$) and accelerates query-time scoring by $\times12.5$, with only 68\,ms of GPU indexing overhead per page. Experiments on a multimodal RAG deployment further show that the most effective compression operator can depend on the document domain, motivating modular compression rather than a single universal compression strategy.
\end{abstract}

\section{Introduction}
Multimodal document retrieval is needed whenever the meaning of a document is carried not only by its text, but also by its layout, tables, figures, and visual elements. This is common in practical corpora such as leaflets, posters, schedules, and infographics, where converting pages into text before retrieval can discard relations between modalities. Recent vision-language retrievers address this limitation by preserving the page as a visual representation. In particular, ColPali~\citep{faysse2025colpali} and related late-interaction retrievers represent a page with hundreds of patch-level vectors and retrieve documents through token-to-patch \maxsim{} matching, following the late-interaction formulation of ColBERT~\citep{khattab2020colbert}. This fine-grained representation improves visual retrieval, but makes the index substantially more expensive: in our setting, a page produces $N\!\approx\!10^3$ vectors and occupies 4575\,KB in half precision. At corpus scale, storage and query-time scoring therefore become a practical bottleneck~\citep{cho2024m3docrag}.

A natural solution is to reduce the number of vectors stored per page. Existing approaches can be broadly divided into \emph{selection}, which keeps a subset of the original vectors~\citep{yan2025docpruner, liu2026sap}, and \emph{selection followed by fusion}, which aggregates vectors into a smaller representation~\citep{yan2026ptm, qin2026agc}. However, these approaches leave two questions open. First, what signal should determine which patches are important? Existing methods primarily derive salience from attention within the backbone, although attention is only an indirect proxy for the retrieval operation used at inference time. Second, once important patches have been identified, how should they be compressed into a fixed budget of vectors? In particular, it is unclear whether spatial information about the page should help determine how vectors are grouped.
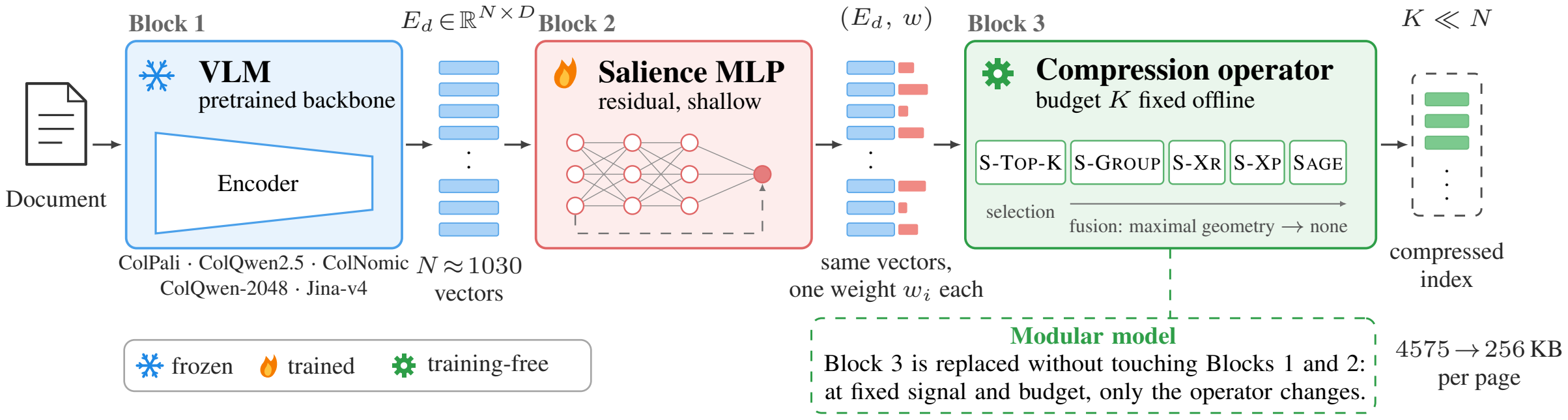
\begin{figure*}[h!]
\centering
\begin{tikzpicture}[x=1cm,y=1cm]
\pic at (0.25,-0.20) {doc};
\node[pblab] at (0.55,-0.55) {Document};
\draw[pbarrow](0.92,0.0)--(1.22,0.0);
\draw[draw=pbBlue!80,fill=pbBlueFill,rounded corners=3pt,line width=0.7pt](1.26,-1.05) rectangle (4.06,1.05);
\pic at (1.57,0.70) {snow=0.17};
\node[font=\footnotesize\bfseries,anchor=west] at (1.86,0.74) {VLM};
\node[font=\scriptsize,anchor=west] at (1.86,0.43) {pretrained backbone};
\draw[draw=pbBlue!80,fill=white,line width=0.6pt](1.56,0.12)--(3.76,-0.12)--(3.76,-0.66)--(1.56,-0.90)--cycle;
\node[font=\scriptsize] at (2.60,-0.39) {Encoder};
\node[align=center,inner sep=1pt,black!85,font=\fontsize{6}{7.2}\selectfont] at (2.66,-1.34)
  {ColPali $\cdot$ ColQwen2.5 $\cdot$ ColNomic\\ColQwen-2048 $\cdot$ Jina-v4};
\draw[pbarrow](4.10,0.0)--(4.38,0.0);
\vstack{4.74}{0.60}
\node[pblab] at (4.74,1.28) {$E_d\!\in\!\mathbb{R}^{N\times D}$};
\node[pblab] at (4.74,-1.36) {$N\!\approx\!1030$\\vectors};
\draw[pbarrow](5.10,0.0)--(5.38,0.0);
\draw[draw=pbRed,fill=pbRedFill,rounded corners=3pt,line width=0.7pt](5.42,-1.05) rectangle (8.22,1.05);
\pic at (5.71,0.72) {flame=0.24};
\node[font=\footnotesize\bfseries,anchor=west] at (5.92,0.74) {Salience MLP};
\node[font=\scriptsize,anchor=west] at (5.92,0.43) {residual, shallow};
\begin{scope}[every node/.style={circle,draw=pbRed,fill=white,inner sep=0pt,minimum size=0.17cm,line width=0.45pt}]
  \foreach \x/\n in {5.82/a,6.40/b,6.98/c}{\foreach \y/\m in {0.02/1,-0.30/2,-0.62/3}{\node(\n\m) at (\x,\y){};}}
  \node[fill=pbRed!85] (o) at (7.72,-0.30){};
\end{scope}
\foreach \i in {1,2,3}{\foreach \j in {1,2,3}{
  \draw[black!45,line width=0.25pt](a\i)--(b\j); \draw[black!45,line width=0.25pt](b\i)--(c\j);}
  \draw[black!45,line width=0.25pt](c\i)--(o);}
\draw[black!55,line width=0.45pt,dashed,-{Latex[length=2.2pt,width=2pt]}](a3.south)--(5.82,-0.90)--(7.72,-0.90)--(o.south);
\draw[pbarrow](8.26,0.0)--(8.54,0.0);
\vstack{8.82}{0.48}
\foreach \y/\l in {0.78/0.16,0.56/0.30,0.34/0.10,0.12/0.26,-0.42/0.28,-0.64/0.09,-0.86/0.20}{
  \fill[wbar](9.10,\y-0.055) rectangle (9.10+\l,\y+0.055);}
\node[pblab] at (8.98,1.28) {$(E_d,\,w)$};
\node[pblab] at (8.98,-1.36) {same vectors,\\one weight $w_i$ each};
\draw[pbarrow](9.46,0.0)--(9.74,0.0);
\draw[draw=pbGreen,fill=pbGreenFill,rounded corners=3pt,line width=0.7pt](9.78,-1.05) rectangle (13.95,1.05);
\pic at (10.11,0.72) {gear=0.17};
\node[font=\footnotesize\bfseries,anchor=west] at (10.36,0.74) {Compression operator};
\node[font=\scriptsize,anchor=west] at (10.36,0.43) {budget $K$ fixed offline};
\node[opbox,anchor=west] (o1) at (9.88,-0.18) {\stopk{}};
\node[opbox,right=0.04cm of o1] (o2) {\sgroup{}};
\node[opbox,right=0.04cm of o2] (o3) {\sxr{}};
\node[opbox,right=0.04cm of o3] (o4) {\sxp{}};
\node[opbox,right=0.04cm of o4] (o5) {\sage{}};
\node[font=\fontsize{5.6}{6.4}\selectfont,black!70,anchor=north] at (o1.south|-0,-0.47) {selection};
\draw[black!55,line width=0.4pt,-{Latex[length=2pt,width=1.8pt]}](o2.south west|-0,-0.60)--(o5.south east|-0,-0.60);
\node[font=\fontsize{5.6}{6.4}\selectfont,black!70,anchor=north] at ($(o2.south west|-0,-0.62)!0.5!(o5.south east|-0,-0.62)$) {fusion: maximal geometry $\rightarrow$ none};
\draw[pbarrow](14.00,0.0)--(14.28,0.0);
\draw[black!70,dashed,rounded corners=2pt,line width=0.55pt](14.32,-0.72) rectangle (15.02,0.72);
\foreach \y in {0.46,0.24,0.02}{\draw[gbar](14.45,\y-0.065) rectangle (14.89,\y+0.065);}
\node[font=\scriptsize] at (14.67,-0.30) {$\vdots$};
\node[pblab] at (14.67,1.28) {$K\ll N$};
\node[pblab] at (14.67,-1.22) {compressed\\index};
\draw[pbGreen,dashed,line width=0.55pt](11.86,-1.05)--(11.86,-1.90);
\node[draw=pbGreen,dashed,rounded corners=3pt,line width=0.55pt,fill=white,
      text width=5.55cm,align=center,inner sep=2.5pt,font=\scriptsize] at (11.08,-2.24)
  {\textcolor{pbGreen}{\textbf{Modular model}}\\
   Block~3 is replaced without touching Blocks~1 and~2:\\at fixed signal and budget, only the operator changes.};
\node[pblab] at (15.00,-2.24) {$4575\!\rightarrow\!256$\,KB\\per page};
\foreach \x/\t in {1.26/Block 1,5.42/Block 2,9.78/Block 3}{
  \node[font=\scriptsize\bfseries,black!60,anchor=south west,inner sep=0.5pt] at (\x,1.12) {\t};}
\begin{scope}[shift={(1.36,-2.24)}]
  \draw[black!35,rounded corners=3pt,line width=0.5pt](-0.12,-0.26) rectangle (4.62,0.26);
  \pic at (0.14,0) {snow=0.13};      \node[pblab,anchor=west] at (0.32,0) {frozen};
  \pic at (1.34,-0.01) {flame=0.18}; \node[pblab,anchor=west] at (1.50,0) {trained};
  \pic at (2.72,0) {gear=0.13};      \node[pblab,anchor=west] at (2.92,0) {training-free};
\end{scope}
\end{tikzpicture}
\caption{\method{} in three blocks. Block~1 is frozen and cached; Block~2 is trained once per backbone on \maxsim{} attribution targets and applied without any query; Block~3 is training-free and is the only block that changes between the rows of every experiment below.}
\label{fig:pipeline}
\end{figure*}

We address these questions with a post-hoc, query-agnostic compression framework built around two modular blocks. \textbf{Block 2} (Salience MLP) learns a lightweight salience head on top of a frozen vision-language retriever (VLM) in  \textbf{Block 1}. Rather than distilling attention, it is trained from soft \maxsim{} attribution, directly aligning the salience signal with the retrieval operation used by the index. The head is trained once per backbone in GPU-minutes and produces a relevance weight for every patch. \textbf{Block 3} (Compression operator) then compresses the weighted patch representation to a fixed budget $K \ll N$. It combines selection and fusion in a single weighted objective, and can be instantiated with different assumptions about page geometry. Because the two blocks are independent, the same retrieval-aligned salience signal can be evaluated with different compression operators without changing the backbone or retraining the salience model. Figure~\ref{fig:pipeline} summarizes this pipeline.

This modular design lets us study the role of the compression operator separately from the salience signal. Across ViDoRe v2 and JinaVDR, we find that adding page geometry to the fusion process consistently reduces retention, with a gap of up to 21.0 points at a 5\% budget. At 64 vectors per page, our geometry-free operator retains 96.6\% of the uncompressed nDCG@5, compared with 95\% for \agc{}~\citep{qin2026agc}, despite keeping the backbone frozen (\textbf{Block 1}). The resulting index is 17.9$\times$ smaller and query-time scoring is 12.5$\times$ faster. On an internal multimodal RAG deployment, however, the preferred compression operator changes with the corpus, showing that the modular choice of {\bf Block 3} (Compression operator) can matter in practice.

\section{Related Work}
\label{sec:related}

Late-interaction retrievers expose a large set of document vectors, and several lines of work reduce the cost of using these representations without changing the retrieval backbone. We focus here on methods that operate on the representation itself, with particular attention to approaches that reduce the number of stored vectors.

\paragraph{Reducing the cost of multi-vector retrieval.}
Some methods reduce the cost of storing or searching multi-vector representations without reducing the number of vectors produced by the encoder. Product quantization and related techniques compress the vectors themselves~\citep{jegou2011pq, bach2025hpccolpali}, while MUVERA~\citep{dhulipala2024muvera} replaces expensive multi-vector candidate generation with a data-oblivious proxy for Chamfer similarity. PLAID~\citep{santhanam2022plaid} reduces query-time computation by pruning centroids. These approaches address memory or search cost, but leave the number of patch vectors in the index unchanged. Our focus is complementary: reducing the representation itself.

\paragraph{Reducing the number of document vectors.}
Two main strategies have been explored. \emph{Selection} methods retain a subset of the original patch vectors. DocPruner~\citep{yan2025docpruner} uses final-layer EOS attention to score patches, while \sap{}~\citep{liu2026sap} derives patch importance from an intermediate visual attention graph. These methods preserve the original embeddings, but their salience signals are based on encoder attention rather than on the retrieval score itself.

A second line combines selection with \emph{fusion}. Prune-then-Merge~\citep{yan2026ptm} clusters vectors after an attention-based pruning step, while \agc{}~\citep{qin2026agc} selects seed tokens using learned attention and aggregates assigned tokens into a smaller representation. These methods demonstrate that fusion can retain retrieval quality under aggressive compression, but they either rely on attention-derived salience or require backbone fine-tuning. In particular, \agc{} is not directly applicable to an already-indexed frozen backbone, which motivates our post-hoc setting.

\paragraph{Our position.}
The literature leaves two questions largely coupled. First, \emph{what should define patch importance?} Attention describes interactions inside the encoder, whereas our retrieval objective is determined by \maxsim{} at inference time. Second, \emph{how should important patches be fused under a fixed budget?} Existing fusion methods use their salience signal for selection or seed construction, rather than studying the compression operator independently. We therefore separate these two decisions: we learn a query-agnostic salience signal from \maxsim{} attribution and use it as a fixed input to a family of budgeted fusion operators that differ in how much page geometry they exploit. This separation allows us to study the compression operator independently of the backbone and the salience signal.

\section{Proposed Framework (\method{})}
\label{sec:method}

\method{} is a post-hoc, query-agnostic framework for reducing the number of patch vectors stored for each document while preserving the retrieval behaviour of the original late-interaction index. Given a page encoded into $N_d$ patch vectors, the method produces a fixed-budget representation of $K \ll N_d$ vectors. The compression is factorised into three modular blocks: \textbf{Block~1} is the frozen vision-language encoder that produces the original patch representation; \textbf{Block~2} learns a query-agnostic salience signal from soft \maxsim{} attribution; and \textbf{Block~3} uses this signal to compress the page to the target budget through a budgeted selection or fusion operator. The three blocks are separated so that the salience signal and the compression operator can be changed independently, allowing us to study how the choice of compression operator affects retrieval while keeping the backbone and salience signal fixed. Figure~\ref{fig:pipeline} illustrates the complete pipeline.

\subsection{Block 1: Frozen visual document encoding}
\label{sec:encoder}

Block~1 encodes each document into the original patch-level representation
used by the late-interaction retriever. The vision-language encoder is kept
frozen throughout training and compression, so \method{} operates entirely
post-hoc on the representations produced by the original retriever.

Given a document $d$, the encoder produces a set of $L_2$-normalised patch
vectors
$E_d = \{p_1,\ldots,p_{N_d}\}$, where $p_i \in \mathbb{R}^D$ and $N_d$ is typically
on the order of $10^3$. A query $q$ is encoded into
$E_q = \{q_1,\ldots,q_{N_q}\}$, where $q_t \in \mathbb{R}^D$, and the
late-interaction score is computed as
\begin{equation}
\maxsim(E_q,E_d)
=
\sum_{t=1}^{N_q}
\max_{1\leq i\leq N_d} q_t^\top p_i .
\label{eq:maxsim}
\end{equation}
Since each document is represented by a large number of patch vectors,
\method{} compresses $E_d$ into a fixed-budget representation
$\hat{E}_d=C_K(E_d)=\{\hat{p}_1,\ldots,\hat{p}_K\}$, where
$\hat{p}_k\in\mathbb{R}^D$ and $K\ll N_d$, computed independently of the
query.

\subsection{Block 2: Retrieval-aligned salience}
\label{sec:signal}

Block~2 assigns each patch vector in the document representation $E_d$ a
query-agnostic salience score. The signal is distilled from the patches that
contribute to $\maxsim{}$ over multiple relevant queries, and is then
predicted from the patch representation alone. This makes the signal
available at indexing time, without requiring the query to be known.

\begin{figure}[t]
\centering
\includegraphics[width=\linewidth]{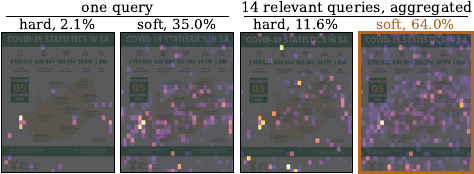}
\caption{Hard and soft $\maxsim{}$ attribution targets on one training page,
shown for one query and aggregated over its relevant queries. The soft target
provides a denser signal by assigning attribution to strong near-maximal
matches. The framed panel shows the target used to train Block~2.}
\label{fig:target}
\end{figure}

\paragraph{Retrieval-derived attribution.}
For a document $d$ and its set of relevant training queries $\mathcal{Q}_d$,
we compute, for each $q\in\mathcal{Q}_d$, the patch--token similarity matrix
\begin{equation}
A^{(q,d)} = E_q E_d^\top \in \mathbb{R}^{N_q\times N_d},
A^{(q,d)}_{ti} = q_t^\top p_i ,
\label{eq:attribution_matrix}
\end{equation}
where $E_q$ and $E_d$ are stacked row-wise as matrices. For every patch
$i\in\{1,\ldots,N_d\}$, the hard attribution counts how often $i$ is selected by $\maxsim{}$
across all query tokens of relevant queries:
\begin{equation}
a^{\mathrm{hard}}_i
\propto
\sum_{q\in\mathcal{Q}_d}
\sum_{t=1}^{N_q}
\mathds{1}\!\left[
i=\arg\max_{1\leq j\leq N_d} A^{(q,d)}_{tj}
\right],
\label{eq:hard}
\end{equation}
where $\mathds{1}[\cdot]$ is the indicator function and the counts are
normalised to sum to one over the page. This directly reflects the retrieval operation, but assigns all attribution
to the single best patch for each token. We therefore also consider a soft
attribution, which distributes the attribution among patches according to
their similarity, so for every patch $i\in\{1,\ldots,N_d\}$:
\begin{equation}
a^{\mathrm{soft}}_i
\propto
\sum_{q\in\mathcal{Q}_d}
\sum_{t=1}^{N_q}
\frac{\exp(A^{(q,d)}_{ti}/\tau)}
{\sum_{j=1}^{N_d}\exp(A^{(q,d)}_{tj}/\tau)},
\label{eq:soft}
\end{equation}
where $\tau>0$ is a temperature, and the target is rescaled so that its
maximum over the page is one.
Figure~\ref{fig:target} illustrates both targets: the hard target credits only the patches selected by \maxsim{}, whereas the soft target also credits strong near-maximal matches and gives a denser signal across relevant regions, so we use it to train the predictor.

\paragraph{Query-agnostic predictor.}
The attribution targets are computed offline from relevant training queries.
We then train a lightweight predictor, with parameters
$\phi=\{W_1,b_1,w_2,b_2,w_{\mathrm{skip}}\}$, to predict the soft attribution
from each patch vector $p_i\in E_d$ alone:
\begin{equation}
\begin{aligned}
h_i &= \operatorname{LN}\!\left(
\operatorname{GELU}(W_1p_i+b_1)\right),\\
s_i &= \sigma\!\left(
w_2^\top h_i+w_{\mathrm{skip}}^\top p_i+b_2
\right),
\end{aligned}
\label{eq:mlp}
\end{equation}
where $W_1,b_1$ parameterise the hidden layer, $w_2,b_2$ the scalar
prediction head, $w_{\mathrm{skip}}$ the linear skip connection, and
$\sigma$ the sigmoid function. We train $\phi$ to match the soft attribution
both in magnitude and in relative ordering. The objective combines a
squared regression loss
\begin{equation}
\mathcal{L}_{\mathrm{reg}}(\phi)
=
\frac{1}{|\mathcal{V}|}
\sum_{i\in\mathcal{V}}
\left(s_i-a_i^{\mathrm{soft}}\right)^2,
\label{eq:loss_reg}
\end{equation}
where $\mathcal{V}$ is the set of training patches, with a margin-ranking loss
\begin{equation}
\begin{split}
\mathcal{L}_{\mathrm{rank}}(\phi) = \frac{1}{|\mathcal{P}|} \sum_{(i,j)\in\mathcal{P}} \max \Big( 0,\, m - \\ \operatorname{sgn} \big(a_i^{\mathrm{soft}}-a_j^{\mathrm{soft}}\big)
\times (s_i-s_j) \Big),
\end{split}
\label{eq:loss_rank}
\end{equation}
where $\mathcal{P}$ is a set
of sampled patch pairs within each page, $m>0$ is the ranking margin, and
$\operatorname{sgn}(\cdot)$ denotes the sign function. The final objective is
\begin{equation}
\mathcal{L}(\phi)
=
\mathcal{L}_{\mathrm{reg}}(\phi)
+
\lambda\mathcal{L}_{\mathrm{rank}}(\phi),
\label{eq:loss}
\end{equation}
where $\lambda$ controls the contribution of the ranking term. The resulting
scores $s=(s_1,\ldots,s_{N_d})$ form the query-agnostic salience signal passed to
Block~3.
\subsection{Block 3: Budgeted compression operators}
\label{sec:operators}

Block~3 takes as input the original patch representation $E_d$ produced by
Block~1 and the query-agnostic salience scores $s=(s_1,\ldots,s_{N_d})$
produced by Block~2, and transforms these $N_d$ patch vectors into at most
$K$ stored vectors. We use five operators that differ only in how they use
the salience signal and page geometry: \stopk{} performs selection without
fusion, \sgroup{} uses explicit spatial and retrieval-profile constraints,
\sxr{} and \sxp{} use soft positional constraints through an augmented
clustering space, and \sage{} removes geometry altogether. Since all
operators share the same budget $K$ and the same salience signal, this family
isolates the effect of the compression operator while keeping the encoder and
the salience predictor fixed. \stopk{} and \sgroup{} use the scores $s_i$
directly, whereas the three $k$-means-based operators use the floored weights
$w_i=\max(s_i,\varepsilon_w)$, which keep every weight strictly positive.
The four fusion operators are presented in decreasing order of page geometry,
from \sgroup{} to \sage{}, while \stopk{}, which performs no grouping, serves
as the selection reference.

\paragraph{Retrieval profiles.} \sgroup{} and \sxr{} need a similarity
between patches that reflects how they respond to queries, without depending
on the query seen at retrieval time. We encode a fixed bank of probe queries,
drawn from the training queries, with the same frozen backbone, and stack all
their tokens into $\Pi\in\mathbb{R}^{M\times D}$, where $M$ is the total
number of tokens in the bank. The \emph{retrieval profile} of patch $i$ is
$r_i=\Pi p_i/\lVert\Pi p_i\rVert_2\in\mathbb{R}^M$; patches with similar
profiles respond alike across the bank, whatever their position.

\paragraph{\stopk{} (selection, no fusion).} Keeps the $K$ patches of highest predicted salience. Every stored vector is an original embedding, which makes it the selection-only control against which the fusion operators are compared. Reducing the budget can only remove vectors, so below the number of distinct \maxsim{}-relevant regions on a page, whole regions go.

\paragraph{\sgroup{} (maximal geometry).} \sgroup{} merges patches only when
they are both spatially adjacent and behaviourally similar. Let
$x_i\in\mathbb{R}^2$ be the grid coordinates of patch $i$, recovered from its
token position. Two patches $i$ and $j$ are compatible if
\begin{equation}
\underbrace{\lVert x_i - x_j\rVert_2 < \varepsilon_{\text{pos}}}_{\text{spatial}}
\quad\text{and}\quad
\underbrace{\lVert r_i - r_j\rVert_2 < \varepsilon_{\text{prof}}}_{\text{behavioural}} ,
\label{eq:sgroup}
\end{equation}
where $\varepsilon_{\text{pos}}$ is a spatial radius in grid units and
$\varepsilon_{\text{prof}}$ a fixed threshold, calibrated once as a percentile
of pairwise profile distances over a sample of pages. Grouping is greedy:
patches are visited by decreasing salience $s_i$, and the highest-salience
unassigned patch becomes the anchor of a new group, which absorbs every
unassigned patch compatible with that anchor. Each group $\mathcal{G}_g$ is
then fused by a salience softmax,
\begin{equation}
\hat p_g=\sum_{i\in\mathcal{G}_g}
\frac{\exp(s_i/\tau_f)}{\sum_{j\in\mathcal{G}_g}\exp(s_j/\tau_f)}\,p_i ,
\label{eq:sgroup_fuse}
\end{equation}
where the temperature $\tau_f$ controls how strongly the most salient
patches dominate the fused vector. Because the radii bound the size of each
group, a page can yield more than $K$ groups. \sgroup{} therefore performs
fusion and then selection: out of the $n_g$ groups, it keeps the
$\min(n_g,K)$ with the highest summed salience $\sum_{i\in\mathcal{G}_g}s_i$
and discards the others. It is thus the only fusion operator that deletes
patches, a property analysed in \S\ref{sec:isolate}.
\paragraph{\sxr{} and \sxp{} (soft geometry).} \sxr{} replaces the hard radii by an augmented feature space in which $k$-means finds the clusters, concatenating ($\oplus$) a standardised positional block to a standardised profile block,

\begin{equation}
\begin{aligned}
z_i &= \left[\beta\tilde x_i \oplus \tilde r_i\right] \in \mathbb{R}^{2+M},
\\
\tilde x_i &= \tfrac{x_i-\mu_x}{\sigma_x\sqrt{2}},
\qquad
\tilde r_i = \tfrac{r_i-\mu_r}{\sigma_r\sqrt{M}}.
\end{aligned}
\label{eq:sxr}
\end{equation}
where $\mu$ and $\sigma$ are the per-dimension mean and standard deviation of each block over the patches of the page, so each block contributes on a comparable scale and $\beta$ sets the ratio between them. \sxp{} is identical except that the profile block becomes the patch embedding under the same standardisation, $z_i = [\beta\tilde x_i \oplus \tilde p_i] \in \mathbb{R}^{2+D}$. In both cases the stored vector is the salience-weighted mean of the cluster's \emph{original} embeddings, so changing the clustering space does not change what the index contains. The pair matters more than either operator: \sxr{} differs from \sage{} in two respects at once, whereas \sxp{} carries the same positional block and differs only in what it is concatenated to, so $(\sxr{},\sxp{})$ varies the non-positional features and $(\sxp{},\sage{})$ the positional block.
\paragraph{\sage{} (geometry-free).} Drop coordinates and profiles, run salience-weighted $k$-means on the patch embeddings and store the renormalised weighted cluster means, minimising
\begin{equation}
J(\{\mathcal{G}_k\},\{c_k\}) = \sum\nolimits_{k}\sum\nolimits_{i\in\mathcal{G}_k} w_i \lVert p_i - c_k\rVert_2^2,
\label{eq:wkmeans}
\end{equation}
with $c_k = \sum_{i\in\mathcal{G}_k} w_i p_i / \sum_{i\in\mathcal{G}_k} w_i$. Here selection and fusion are one objective rather than two stages. No patch is ever deleted, yet the weights act as a soft selection throughout the clustering: they bias the $k$-means++ seeding, scale each patch's pull on its centroid at every Lloyd update, and decide which restart is kept. A patch with $w_i \to 0$ stops influencing any stored centroid, which is pruning without deletion, and a patch with large relative $w_i$ dominates its cluster's mean and absorbs its near-duplicates, which is merging (Appendix~\ref{sec:continuum}).

\section{Experimental Setup}

\paragraph{Corpora.} ViDoRe v2 \citep{mace2025vidore2} provides the in-domain
evaluation over four splits: biomedical lectures (\texttt{bio}), economics
(\texttt{econ}), and synthetic and human-labelled ESG reports
(\texttt{esg\_r}, \texttt{esg\_h}). JinaVDR \citep{gunther2025jina} provides
15 out-of-distribution splits in nine languages. The \intcorpus{}
deployment corpus contains 70 pages of flyers, posters, infographics, memos
and a booklet from the prevention domain, with 50 queries written around a
synthetic patient persona and annotated with graded judgements and hard
negatives.

\paragraph{Backbones and baselines.} We evaluate ColPali, ColQwen2.5,
ColNomic \citep{nomic2025multimodal}, Jina-v4 \citep{gunther2025jina} and the
2048-dimensional Qwen2.5-VL \citep{bai2025qwen25vl} checkpoint of \agc{}
(ColQwen-2048); the \intcorpus{} corpus uses ColPali. \agc{} is the only baseline
re-executed end to end, from its official checkpoint; our reproduction
reaches 59.6 nDCG@5 against the published 60.0. \sap{} and Prune-then-Merge
are compared through their published tables.

\paragraph{Metric.} We report \emph{retention}, the fraction of uncompressed
nDCG@5 \citep{jarvelin2002ndcg} preserved after compression,
\begin{equation}
\rho_K(C)=\frac{\mathrm{nDCG@5}\big(E_q,C_K(E_d)\big)}{\mathrm{nDCG@5}\big(E_q,E_d\big)},
\label{eq:retention}
\end{equation}
which removes base-index differences between backbones and harnesses.
Benchmark-level retention is the mean of per-split retentions, published
tables are recomputed under this convention, and differences below two points
are treated as ties.
\paragraph{Implementation and hyperparameters.} The salience head is trained
once per backbone on the 10{,}000 query-richest pages of ViDoRe v1 (55{,}399
query--page pairs), disjoint from all evaluation corpora, in about 330\,s on a
single T4. We report an absolute budget $K=64$, matching \agc{}, and relative
budgets $K=\lceil\alpha N_d\rceil$ with $\alpha\in\{5,10,\ldots,30\}\%$.
Hyperparameters were fixed once from simple constraints and never tuned on
evaluation data: $\tau=0.05$ keeps the soft target close to the \maxsim{}
arg-max, $m=0.1$ is set relative to the $[0,1]$ sigmoid range with
$\lambda=0.5$, $\varepsilon_{\text{pos}}=2$ admits the eight neighbouring
patches, and $\beta=1$ weights both blocks of Eq.~\eqref{eq:sxr} equally.
The full list is given in Appendix~\ref{app:hparams}; only the predictor
design (Appendix~\ref{app:predictor}) and the salience weighting
(Appendix~\ref{app:weight}) were compared.

\paragraph{Cost accounting.} We charge four stages: [1] encode,
[2] salience, [3] compress and [4] query-time \maxsim{}
(Appendix~\ref{app:flops}). Storage is $S(K)=2KD$ bytes in half
precision, so at a given $K$ compressors differ only in retention.
\sage{}'s $k$-means runs in batched GPU tensor operations
(Appendix~\ref{app:gpu}).
\section{Results}
\label{sec:results}

\subsection{R1: a monotone \gpen{}}
\label{sec:r1}
\begin{figure*}[t]
\centering
\includegraphics[width=\linewidth]{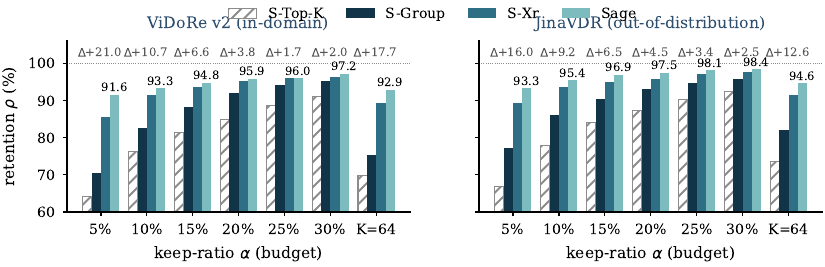}
\caption{The \gpen{} at fixed salience and budget, averaged over the five backbones. The hatched bar is the pure-selection control, off the geometry axis; fusion operators are shaded from dark (maximal page geometry) to light (none). $\Delta$ is $\sage{}-\sgroup{}$.}
\label{fig:gradient}
\end{figure*}

\begin{table*}[t]
\centering\footnotesize
\setlength{\tabcolsep}{3.0pt}
\begin{tabular}{@{}l r r r r r r @{\hspace{8pt}} r r r r r r@{}}
\toprule
& \multicolumn{6}{c}{ViDoRe v2 (in-domain)} & \multicolumn{6}{c}{JinaVDR (out-of-distribution)}\\
\cmidrule(lr){2-7}\cmidrule(lr){8-13}
Operator ($K=64$) & CQ-2048 & CPali & CQ2.5 & CNom & Jina & avg & CQ-2048 & CPali & CQ2.5 & CNom & Jina & avg \\
\midrule
\stopk{} \ \emph{selection only}      & 80.0 & 56.8 & 75.2 & 71.3 & 65.2 & 69.7 & 73.3 & 65.9 & 75.4 & 78.3 & 75.1 & 73.6 \\
\sgroup{} \ \emph{max.\ geometry}     & 88.3 & 68.9 & 82.1 & 66.7 & 69.9 & 75.2 & 79.9 & 82.0 & 83.2 & 83.7 & 81.2 & 82.0 \\
\sxr{} \ \emph{pos.\ $\oplus$ profile}  & 94.7 & 86.6 & 89.5 & 84.0 & \best{91.5} & 89.3 & 90.8 & 91.3 & 90.9 & 92.2 & 92.9 & 91.6 \\
\sxp{} \ \emph{pos.\ $\oplus$ embed.}   & 94.6 & 84.7 & 90.9 & 85.1 & 89.0 & 88.9 & 91.3 & 91.7 & 92.1 & 93.0 & 92.4 & 92.1 \\
\sage{} \ \emph{geometry-free}        & \best{96.6} & \best{91.8} & \best{95.1} & \best{90.3} & 90.5 & \best{92.9} & \best{93.7} & \best{95.2} & \best{94.9} & \best{95.5} & \best{93.6} & \best{94.6} \\
\midrule
\agc{} \ \emph{published}             & 95.0 & -- & -- & -- & -- & -- & -- & -- & -- & -- & -- & -- \\
\agc{}$^{\dagger}$ \emph{reproduced}   & 96.0 & -- & -- & -- & -- & -- & 90.1 & -- & -- & -- & -- & -- \\
\bottomrule
\end{tabular}
\caption{Retention $\rho_{64}$ (\%) at the \agc{}-matched budget of 64 vectors per page. The five operators share the salience, so the ordering is attributable to the operator. Every operator row keeps the backbone frozen and the two \agc{} rows do not; \sage{} is ahead of both, in domain and out of it.}
\label{tab:k64}
\end{table*}
Figure~\ref{fig:gradient} and Table~\ref{tab:k64} give the internal comparison.
\stopk{}, the selection-only control, is not a fusion operator and sits off the axis; it stays below every fusion operator (64.1\% at 5\% in domain).
Among the fusion operators, averaged over backbones, retention decreases with the amount of page geometry used, at every budget and on both benchmarks. At 5\% in-domain it climbs from 70.6\% (\sgroup{}, maximal geometry) to 85.6 and 86.1\% (the soft-geometry operators, which share a positional block and are one rung, not two) to 91.6\% (\sage{}, geometry-free): 21.0 points between the most and the least geometric operator with the same signal driving both, and 16.0 out of distribution. From 25 to 30\% kept practically every operator performs well and the penalty shrinks to about two points, so the differences that matter are at aggressive ratios, which is where everything below argues.

One explanation is that \maxsim{} scores a page in embedding space, so a merge must preserve behavioural equivalence (patches responding to the same query tokens), and such patches are often not contiguous on the page. The next subsection tests part of this reading.

\subsection{Attributing the penalty to position}
\label{sec:isolate}

Read alone, $\sxr{} < \sage{}$ admits a second explanation with nothing to do with geometry: profile space might simply be worse to cluster in. \sxp{} separates the two, and Appendix~\ref{app:deltas} decomposes the penalty into $\Delta_{\text{geom}}=\sage{}-\sgroup{}$, $\Delta_{\text{pos}}=\sage{}-\sxp{}$ and $\Delta_{\text{space}}=\sxp{}-\sxr{}$.

\paragraph{The clustering features cost nothing.} \sxr{} and \sxp{} differ only in whether position is concatenated to a 2043-dimensional profile or a 128-dimensional embedding. Across all fourteen operating points $\Delta_{\text{space}}$ never exceeds 0.9 points and is negative in four, so which is ahead is decided by the budget, not the space: the competing explanation is refuted, and by the operator built in the space it favours.

\paragraph{The positional block is what costs.} \sxp{} and \sage{} share the weights, the budget, the aggregation rule and the vectors aggregated, and $\Delta_{\text{pos}}$ reaches $+5.5$ points in-domain at 5\% and $+4.0$ at $K=64$. The full penalty is larger still, 21.0 against 5.5 at 5\%, and the difference is the deletion step: a hard radius forbids a group from spanning two distant regions and the top-$K$ cut then removes the patches of every group it drops, whereas $\beta\tilde x_i$ only biases clustering toward contiguity. Geometry behaves as a dose. The pooling baselines of the Prune-then-Merge paper, which merge strictly by position on coordinates correct by construction, agree: 66.1 to 74.6\% at 25\% kept, against our 95.7 to 96.8\%.

\subsection{R2: fusion beats selection, and beats the published state of the art}
\label{sec:r2}

\begin{table}[t]
\centering\scriptsize
\setlength{\tabcolsep}{2.4pt}
\begin{tabular}{@{}l r r r @{\hspace{3pt}} r r r @{\hspace{3pt}} r r r@{}}
\toprule
& \multicolumn{3}{c}{ColPali} & \multicolumn{3}{c}{ColQwen2\,/\,2.5} & \multicolumn{3}{c}{Jina-v4}\\
\cmidrule(lr){2-4}\cmidrule(lr){5-7}\cmidrule(lr){8-10}
$\gamma$ & 20 & 10 & 5 & 20 & 10 & 5 & 20 & 10 & 5\\
\midrule
Random$^{\ast}$    & 87.8 & 78.5 & 69.4 & 86.0 & 76.1 & 65.2 & 87.8 & 80.5 & 67.5\\
Cluster$^{\ast}$   & 83.4 & 69.0 & 54.4 & 83.5 & 76.2 & 61.7 & 80.8 & 68.0 & 57.1\\
DocPr.$^{\ast}$    & 81.0 & 71.9 & 59.5 & 89.3 & 79.9 & 64.3 & 90.8 & 83.7 & 65.3\\
\sap{}$^{\ast}$    & 93.4 & 90.4 & 76.4 & 91.9 & 88.1 & 78.9 & \best{95.8} & 88.5 & 76.5\\
\midrule
\stopk{}  & 78.0 & 67.7 & 55.9 & 86.0 & 76.5 & 64.6 & 80.7 & 69.1 & 50.5\\
\sxp{}    & 93.1 & \best{91.9} & 84.3 & 95.2 & 94.2 & 83.1 & 92.5 & \best{90.9} & 84.1\\
\sage{}   & \best{95.2} & 91.2 & \best{91.1} & \best{97.2} & \best{94.2} & \best{91.5} & 92.6 & 90.4 & \best{90.0}\\
\midrule
$\sage{}\!-\!\sap{}$ & +1.8 & +0.8 & \best{+14.7} & +5.3 & +6.1 & \best{+12.6} & $-$3.2 & +1.9 & \best{+13.5}\\
\bottomrule
\end{tabular}
\caption{ViDoRe v2 retention (\%) at keep-ratios matched exactly to \sap{}'s grid; rows marked $^{\ast}$ are from \sap{}'s tables. The margin opens where the budget is tightest. Our ColQwen2.5 faces \sap{}'s ColQwen2, the nearest checkpoint.}
\label{tab:sap}
\end{table}

\paragraph{Fusion against selection, same signal.} On both benchmarks and at every budget, every fusion operator that deletes nothing stays above \stopk{}, and the only fusion operator ever to fall below it is \sgroup{}, the one that deletes. \sage{} against \stopk{} is the cleanest contrast, since the two share the signal and differ only in whether the kept vectors are patches or centroids: \sage{} is ahead on every backbone and the margin grows as the budget tightens, reaching 91.1\% against 55.9\% at 5\% on ColPali. The account is mechanical: a dense page has $R$ distinct \maxsim{}-relevant regions, and when $K$ falls below $R$ a selector drops whole regions while a merger places one centroid per region. It predicts that published pruning baselines collapse in the same regime.

\paragraph{Against \sap{}, at identical budgets.} Table~\ref{tab:sap} confirms that prediction on someone else's implementation: at $\gamma=0.05$ we gain $+12.6$ to $+14.7$ points on all three backbones over the strongest published training-free method, and our own selection operator lands at 50.5 to 64.6\% there, with \sap{}'s pruning baselines. At $\gamma=0.20$ the gap changes sign across backbones, a tie at a budget where compression is easy for everyone.

\paragraph{The signal is what separates two clusterings.} \sap{}'s \textsc{Cluster} baseline is, in our vocabulary, a fusion operator with an uninformative signal, and it retains 54.4 to 61.7\% at $\gamma=0.05$ where \sage{} retains 90.0 to 91.5\% on the same backbones. Thirty to thirty-seven points between two clustering methods at one budget is our clearest evidence that Block~2, not the operator family, is where the quality lives.

\paragraph{Against Prune-then-Merge.} Budgets do not align, so we place their published ladder beside our sweep (Appendix~\ref{app:ptm}). On ColQwen2.5 and ColNomic we are ahead of the \ptm{} rows by $+4.6$ and $+4.7$ points in the 25\% band, and of their strongest point at that budget, their own \textsc{SemCluster} baseline, by $+2.7$ and $+4.7$. Both belong here, the first isolating the operator family closest to ours and the second being the harder comparison. \sage{} at a 10\% budget then matches or beats every published point at 25\% kept or below. Jina-v4 is the one backbone where their ladder is above ours: it is trained with pooling objectives, so its embeddings average well, which flatters any fusion operator and shrinks the premium on choosing what to fuse.

\subsection{R3: a frozen backbone matches a fine-tuned one}
\label{sec:r3}

\agc{} buys its retention by fine-tuning the encoder, whereas \method{} keeps the backbone frozen, so the compressor applies to an index that already exists.
Table~\ref{tab:k64} settles the comparison at \agc{}'s own published budget:
\sage{} reaches 96.6\%, matching the 95.0\% of \agc{} under our aggregation and the 96.0\% of our reproduction, on the identical backbone and base index and without touching any weight. The split-level picture is uneven: \sage{} gains 11.6 points on \texttt{esg\_h}, the hardest split in the benchmark, and loses 7.1 on \texttt{esg\_r} (Appendix~\ref{app:agc}).
\agc{}'s own table makes the point a second time, and we would rather state it than leave it to be found: its frozen H-Pool baseline reaches 94.3\% under our aggregation, 0.7 points below the fine-tuned method it is a baseline for. What separates methods here is not whether the encoder was trained but what the operator is given, which is where the 2.3 points between H-Pool and \sage{} come from.

The margin widens under distribution shift. \agc{} is the one baseline we reproduced, so the one we can evaluate on JinaVDR under our own protocol. Across the full sweep (Appendix~\ref{app:agcsweep}) \sage{} is ahead at all fourteen operating points, by $+1.6$ points on average in domain and $+3.8$ out of distribution, more than double, with the largest margins where the budget is tightest. The advantage is concentrated rather than uniform (Appendix~\ref{app:oodsplits}): at 5\% \sage{} beats \agc{} by 25.1 points on German news scans and 10.5 on Hindi government documents. One reading is structural: \agc{}'s salience inherits its fine-tuning distribution, while ours is an attribution from a frozen backbone's own similarities fed to a distribution-free clustering.

\subsection{R4: storage, latency and indexing cost}
\label{sec:r4}

Two facts dominate the per-page accounting (Appendix~\ref{app:cost}). Encoding is the budget, at 1046\,ms per page, and is common to every method; Block~2 is free, at 0.43\,ms and 0.04\% of the encode. Stage [3] is the only place \sage{} could have lost, and on CPU it does, at 1750\,ms of mono-threaded Lloyd iterations against \agc{}'s millisecond of GPU attention; the GPU port brings it to 68\,ms and the total to $\times1.08$ of \agc{}'s, which is indexing parity. What the compression buys recurs instead: against the uncompressed index, storage falls from 4575 to 256\,KB per page at $K=64$, taking the one-million-document projection from 45.8\,TB to 2.6\,TB, and query-time \maxsim{} falls $\times12.5$. Both are paid at every query while the indexing overhead is paid once, so the GPU version repays it after three queries per page.

\subsection{R5: on the internal deployment corpus, the best operator changes}
\label{sec:r5}

On the \intcorpus{} corpus, the deployment setting the method was built for, the predictor is not retrained, so this is a strict out-of-distribution test of the whole pipeline. Fusion still beats selection by a wide margin, 75.2\% for \stopk{} against 94.5\% and above for the $k$-means operators at 5\%, and storage falls as the analytical model predicts. The ordering of the fusion operators does not carry over: \sxr{} is best at five of six budgets and \sgroup{} overtakes \sage{} at the most generous one (Appendix~\ref{app:reversal}). One hypothesis is that on such pages spatial arrangement carries meaning, a pictogram grouped with its label, so that adjacency does track redundancy; the corpus is small and one backbone was run, so we do not conclude on it. What the result does show is that the best operator depends on the type of document or domain, and the factorisation makes that cheap to act on, since switching domain changes Block~3 alone.

\section{Conclusion and Perspectives}

\method{} keeps 5\% of a visual index's vectors at above 91\% of its retrieval quality, and 64 vectors per page at 96.6\%, matching the fine-tuned \agc{} on in-domain dataset, with $\times17.9$ less storage than the uncompressed index. Two modular blocks do the work: a salience head distilled from \maxsim{}, and an operator that uses it as a soft selection inside the fusion. Separating them shows that fusion beats selection throughout, that page geometry costs retention on report-style benchmarks, and that the best operator can change with the domain. Next come a sweep of $\beta$, a larger \intcorpus{} corpus, composition with quantisation, and a \sage{}-V for video, where consecutive frames leave far more redundancy to control.

\section*{Limitations}

Three ablations are outstanding and each would sharpen a claim we make. $\beta$ was fixed at 1 rather than swept and \sxp{} at $\beta=0$ was not run, so $\Delta_{\text{pos}}$ measures the positional block and the per-dimension standardisation together. The two-point tie band is a declared convention rather than a confidence interval: configurations recomputed at several points of the campaign never changed the ordering of the operators, but per-seed dispersion is not tabulated, and a bootstrap over the cached query-level scores would turn the convention into an interval without re-encoding. The %
result on the internal corpus rests on 50 queries over 70 pages with one backbone and needs a larger corpus from the same deployment.

Two scope conditions belong here as well. Page coordinates are reconstructed from the token index rather than read from the processor, which is nearly correct on ColPali's fixed $32\times32$ grid and not on the dynamic-resolution Qwen backbones; the reading survives it, since ColPali pays the largest $\Delta_{\text{pos}}$ rather than the smallest. And except for \agc{}, the external comparisons are read from published tables, so they do not correct for base-index discrepancies between harnesses.

\bibliography{custom}

\appendix

\section{Decomposing the \gpen{}}
Table~\ref{tab:deltas} decomposes the \gpen{} of \S\ref{sec:isolate}
into its three components, at every budget and on both benchmarks.
\label{app:deltas}

\begin{table}[h]
\centering\footnotesize
\setlength{\tabcolsep}{3.4pt}
\begin{tabular}{l r r r r r r r}
\toprule
 & 5\% & 10\% & 15\% & 20\% & 25\% & 30\% & $K$=64 \\
\midrule
\multicolumn{8}{l}{\emph{ViDoRe v2}}\\
$\Delta_{\text{geom}}$  & +21.0 & +10.7 & +6.6 & +3.8 & +1.7 & +2.0 & +17.7\\
$\Delta_{\text{pos}}$   & +5.5 & +1.0 & +0.5 & +1.4 & 0.0 & +0.1 & +4.0\\
$\Delta_{\text{space}}$ & +0.5 & +0.8 & +0.7 & $-$0.7 & 0.0 & +0.8 & $-$0.4\\
\midrule
\multicolumn{8}{l}{\emph{JinaVDR}}\\
$\Delta_{\text{geom}}$  & +16.0 & +9.2 & +6.5 & +4.5 & +3.4 & +2.5 & +12.6\\
$\Delta_{\text{pos}}$   & +3.7 & +1.9 & +1.6 & +0.7 & +0.7 & +0.9 & +2.5\\
$\Delta_{\text{space}}$ & +0.4 & $-$0.1 & +0.2 & +0.9 & +0.4 & $-$0.1 & +0.5\\
\bottomrule
\end{tabular}
\caption{Decomposing the \gpen{}, in retention points, averaged over five backbones. $\Delta_{\text{geom}}=\sage{}-\sgroup{}$ is the full penalty at fixed salience, $\Delta_{\text{pos}}=\sage{}-\sxp{}$ the cost of \sxp{}'s clustering space, $\Delta_{\text{space}}=\sxp{}-\sxr{}$ the clustering features alone.}
\label{tab:deltas}
\end{table}

\section{Prune-then-Merge as a Continuum}
\label{sec:continuum}

The weights of \eqref{eq:wkmeans} do not change which centroid a patch is assigned to; they act through the centroid update, the $k$-means++ seeding \citep{arthur2007kmeanspp} and the choice among restarts. Two limits follow. As $w_i \to 0$ a patch stops influencing any stored centroid, so it is pruned without being deleted; at large relative $w_i$ it dominates its cluster's mean and absorbs its near-duplicates, which is merging. Binarising $w_i \in \{0,1\}$ reproduces the gate of pruning, but not Prune-then-Merge itself, whose second stage is Ward clustering and which deletes what it gates out.

\section{Measured Cost}
\label{app:cost}

\begin{figure*}[h]
\centering
\includegraphics[width=\linewidth]{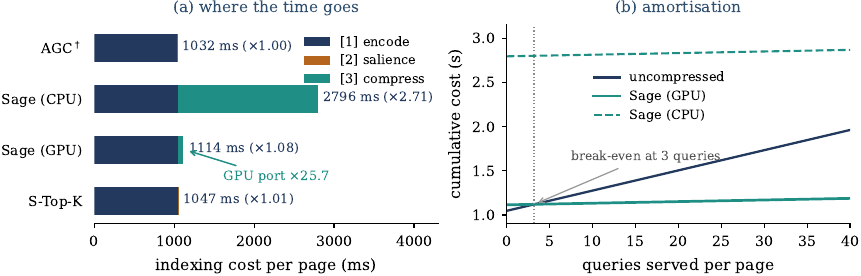}
\caption{Cost on \texttt{econ} (452 pages, one A100, fp16, $K=64$). (a) Indexing cost per page by stage. Encoding dominates and is common to every method, and the GPU port removes \sage{}'s cost weakness, bringing the total from $\times2.71$ \agc{}'s to $\times1.08$. (b) Cumulative cost against queries served per page: the compressed index overtakes the uncompressed one after three queries on GPU, because indexing overhead is paid once while query-time and storage savings recur. Conventions: warm-up before timing, device synchronisation around each stage, median of ten runs, storage read from the serialised file rather than estimated.}
\label{fig:cost}
\end{figure*}

One caveat belongs with the $\times1.08$ ratio: \agc{}'s total is timed on its own fine-tuned checkpoint, whose sequence length and batching are not ours, so the two absolute per-page totals are not a like-for-like subtraction and we report a ratio measured within each pipeline rather than a difference between them. On the arithmetic that is directly comparable, \agc{} does strictly more work, re-encoding $N{+}64$ tokens for 13.9\,TFLOPs against our 13.5.

\section{Per-Split Comparison Against \agc{}}
\label{app:agc}

\begin{table}[h]
\centering\footnotesize
\setlength{\tabcolsep}{3.2pt}
\begin{tabular}{l c r r r r r}
\toprule
Method & C1 & \texttt{bio} & \texttt{econ} & \texttt{esg\_h} & \texttt{esg\_r} & Avg \\
\midrule
SeqResize$^{\ast}$      & \no & 89.1 & 99.3 & 79.1 & 79.3 & 86.7\\
MemTok$^{\ast}$         & \no & 92.5 & 98.3 & 90.8 & 81.4 & 90.8\\
H-Pool$^{\ast}$         & \yes & 97.1 & 96.7 & 89.6 & 93.7 & 94.3\\
\agc{}$^{\ast}$         & \no & 96.1 & 101.1 & 84.8 & 97.9 & 95.0\\
\agc{}$^{\dagger}$      & \no & 95.6 & \best{103.2} & 85.8 & \best{99.1} & 96.0\\
\midrule
\stopk{}                & \yes & 83.3 & 94.8 & 70.4 & 71.5 & 80.0\\
\sgroup{}               & \yes & 90.6 & 100.5 & 83.8 & 78.2 & 88.3\\
\sxr{}                  & \yes & 94.5 & 99.4 & 91.6 & 93.1 & 94.7\\
\sxp{}                  & \yes & 96.0 & 100.1 & 92.1 & 90.4 & 94.6\\
\sage{}                 & \yes & 96.0 & 100.9 & \best{97.4} & 92.0 & \best{96.6}\\
\bottomrule
\end{tabular}
\caption{ViDoRe v2 retention (\%) at 64 vectors per page, ColQwen-2048. Every row compresses the same base index. Rows marked $^{\ast}$ are the \agc{} paper's table converted to retention, each average recomputed as the mean of four per-split ratios, which is why \agc{}$^{\ast}$ reads 95.0 here against the 94.5 its own ratio-of-averages aggregation reports; $^{\dagger}$ is our reproduction. C1 marks a frozen backbone. Values above 100\% on \texttt{econ} come from absorbed noisy patches sharpening \maxsim{}.}
\label{tab:agc}
\end{table}

One number in the \agc{} paper's table lies outside the compression comparison and is worth naming. MetaEmbed reaches 58.8 absolute nDCG@5 at this budget, above what any compressor of this base index attains, ours included. It compresses nothing and is a separately trained retrieval system rather than a post-hoc operator over a fixed index, so it does not answer the question this paper asks, but it bounds what a compressor of a frozen ColQwen-2048 index can be expected to reach.

\section{Full Sweep Against \agc{}}
Table~\ref{tab:ood} extends the $K{=}64$ comparison of Table~\ref{tab:k64}
to the full keep-ratio sweep.

\label{app:agcsweep}

\begin{table}[h]
\centering\footnotesize
\setlength{\tabcolsep}{3.0pt}
\begin{tabular}{l r r r r r r r}
\toprule
 & 5\% & 10\% & 15\% & 20\% & 25\% & 30\% & $K$=64\\
\midrule
\multicolumn{8}{l}{\emph{ViDoRe v2 (in-domain)}}\\
\agc{}$^{\dagger}$ & 96.1 & 96.3 & 97.5 & 96.4 & 96.6 & 96.8 & 96.0\\
\sage{}            & 97.0 & 98.0 & 98.5 & 99.7 & 98.6 & 98.8 & 96.6\\
$\Delta$           & +0.9 & +1.7 & +1.0 & +3.3 & +2.0 & +2.0 & +0.6\\
\midrule
\multicolumn{8}{l}{\emph{JinaVDR (out-of-distribution)}}\\
\agc{}$^{\dagger}$ & 89.1 & 91.3 & 93.1 & 94.5 & 95.8 & 95.4 & 90.1\\
\sage{}            & 94.0 & 96.0 & 97.3 & 97.8 & 98.7 & 98.7 & 93.7\\
$\Delta$           & \best{+4.9} & \best{+4.7} & \best{+4.2} & \best{+3.3} & \best{+2.9} & \best{+3.3} & \best{+3.6}\\
\bottomrule
\end{tabular}
\caption{\sage{} against our reproduced \agc{} on the same backbone, splits and harness. \sage{} is ahead at all fourteen operating points. The margin averages $+1.6$ points in domain and $+3.8$ out of distribution, where every budget clears the two-point band.}
\label{tab:ood}
\end{table}

\begin{figure}[h]
\centering
\includegraphics[width=\linewidth]{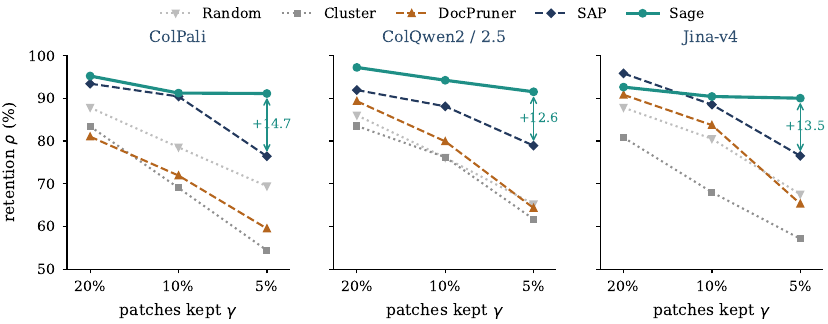}
\caption{The same iso-budget comparison as Table~\ref{tab:sap}, drawn. The published curves fan downward as the budget tightens while \sage{} stays nearly flat, which is the prune-versus-merge mechanism seen from outside our codebase.}
\label{fig:sap}
\end{figure}

\section{Full Keep-Ratio Sweep}
\label{app:sweep}

Table~\ref{tab:sweep} gives the five operators over the full sweep, averaged across the five backbones. The ordering $\stopk{} < \sgroup{} < \{\sxr{}, \sxp{}\} \le \sage{}$ holds at every budget on both benchmarks and the spread widens as the budget tightens. \sgroup{} is the one operator whose output size is not set by $K$: it groups the whole page, ranks groups by summed salience and keeps the top $K$, returning $\min(n_g,K)$ vectors, so its rows are an upper bound on the budget it consumes rather than a measured operating point.

\begin{table}[h]
\centering\footnotesize
\setlength{\tabcolsep}{3.4pt}
\begin{tabular}{l r r r r r r r}
\toprule
Operator & 5\% & 10\% & 15\% & 20\% & 25\% & 30\% & $K$=64\\
\midrule
\multicolumn{8}{l}{\emph{ViDoRe v2 (in-domain)}}\\
\stopk{}  & 64.1 & 76.4 & 81.4 & 85.0 & 88.7 & 91.1 & 69.7\\
\sgroup{} & 70.6 & 82.6 & 88.2 & 92.1 & 94.3 & 95.2 & 75.2\\
\sxr{}    & 85.6 & 91.5 & 93.6 & 95.2 & 96.0 & 96.3 & 89.3\\
\sxp{}    & 86.1 & 92.3 & 94.3 & 94.5 & 96.0 & 97.1 & 88.9\\
\sage{}   & \best{91.6} & \best{93.3} & \best{94.8} & \best{95.9} & 96.0 & \best{97.2} & \best{92.9}\\
\midrule
\multicolumn{8}{l}{\emph{JinaVDR (out-of-distribution)}}\\
\stopk{}  & 66.8 & 77.8 & 84.0 & 87.3 & 90.2 & 92.4 & 73.6\\
\sgroup{} & 77.3 & 86.2 & 90.4 & 93.0 & 94.7 & 95.9 & 82.0\\
\sxr{}    & 89.2 & 93.6 & 95.1 & 95.9 & 97.0 & 97.6 & 91.6\\
\sxp{}    & 89.6 & 93.5 & 95.3 & 96.8 & 97.4 & 97.5 & 92.1\\
\sage{}   & \best{93.3} & \best{95.4} & \best{96.9} & \best{97.5} & \best{98.1} & \best{98.4} & \best{94.6}\\
\bottomrule
\end{tabular}
\caption{Retention (\%) versus keep-ratio, averaged over the five backbones. The four fusion operators are ordered from most to least page geometry; \stopk{} is the pure-selection control and sits off that axis.}
\label{tab:sweep}
\end{table}

Per-backbone curves are in Table~\ref{tab:perbb}. \sage{} is the best of the four operators at 26 of the 35 in-domain operating points. All nine exceptions are \sxr{}, and seven are inside the tie band; only Jina-v4 at 15 and 20\% clears it ($+2.3$, $+3.2$). \sxp{} does not reproduce that exception, trailing \sage{} on Jina-v4 at every budget, and since \sxr{} and \sxp{} carry the same positional block, the inversion is a property of the profile space rather than of the geometry. On ColNomic, \sgroup{} falls below \stopk{} at the two tightest budgets, the only place a fusion operator loses to selection anywhere on the public benchmarks; squeezed that far, the double radius of \eqref{eq:sgroup} forces coarse groups and the top-$K$ step then deletes the patches of everything it drops, so a bad grouping is compounded by a deletion. Out of distribution neither exception survives.

\begin{table}[h]
\centering\scriptsize
\setlength{\tabcolsep}{2.6pt}
\begin{tabular}{@{}l l r r r r r r r@{}}
\toprule
Backbone & Op. & 5\% & 10\% & 15\% & 20\% & 25\% & 30\% & 64\\
\midrule
\multirow{4}{*}{CQ-2048}
 & \stopk{}  & 79.9 & 88.5 & 91.4 & 92.9 & 93.4 & 95.2 & 80.0\\
 & \sgroup{} & 87.8 & 91.0 & 94.4 & 96.0 & 96.7 & 97.2 & 88.3\\
 & \sxr{}    & 92.5 & 96.0 & 96.5 & 98.3 & \best{99.8} & \best{98.9} & 94.7\\
 & \sage{}   & \best{97.0} & \best{98.0} & \best{98.5} & \best{99.7} & 98.6 & 98.8 & \best{96.6}\\
\midrule
\multirow{4}{*}{CPali}
 & \stopk{}  & 55.9 & 67.7 & 74.2 & 78.0 & 83.2 & 85.3 & 56.8\\
 & \sgroup{} & 65.8 & 79.5 & 86.0 & 91.4 & 94.5 & 95.4 & 68.9\\
 & \sxr{}    & 81.8 & \best{91.4} & 91.8 & 92.4 & 93.2 & 94.9 & 86.6\\
 & \sage{}   & \best{91.1} & 91.2 & \best{93.9} & \best{95.2} & \best{95.1} & \best{97.9} & \best{91.8}\\
\midrule
\multirow{4}{*}{CQ2.5}
 & \stopk{}  & 64.6 & 76.5 & 81.7 & 86.0 & 90.8 & 93.4 & 75.2\\
 & \sgroup{} & 73.9 & 84.6 & 88.4 & 91.2 & 92.6 & 93.9 & 82.1\\
 & \sxr{}    & 81.6 & 90.7 & 93.2 & 95.0 & \best{96.9} & 97.3 & 89.5\\
 & \sage{}   & \best{91.5} & \best{94.2} & \best{95.8} & \best{97.2} & 96.8 & \best{98.1} & \best{95.1}\\
\midrule
\multirow{4}{*}{CNomic}
 & \stopk{}  & 69.7 & 80.2 & 84.8 & 87.4 & 91.6 & 93.6 & 71.3\\
 & \sgroup{} & 66.9 & 84.4 & 89.0 & 93.1 & 94.4 & 95.8 & 66.7\\
 & \sxr{}    & 83.6 & 89.6 & 92.9 & 94.6 & 95.6 & \best{97.3} & 84.0\\
 & \sage{}   & \best{88.5} & \best{92.9} & \best{94.4} & \best{94.8} & \best{95.7} & 96.5 & \best{90.3}\\
\midrule
\multirow{4}{*}{Jina-v4}
 & \stopk{}  & 50.5 & 69.1 & 74.8 & 80.7 & 84.7 & 88.2 & 65.2\\
 & \sgroup{} & 58.8 & 73.6 & 83.2 & 89.0 & 93.2 & 93.9 & 69.9\\
 & \sxr{}    & 88.6 & 89.7 & \best{93.8} & \best{95.8} & \best{94.3} & 93.0 & \best{91.5}\\
 & \sage{}   & \best{90.0} & \best{90.4} & 91.5 & 92.6 & 93.9 & \best{94.9} & 90.5\\
\bottomrule
\end{tabular}
\caption{Per-backbone retention (\%) on ViDoRe v2, mean over the four splits. \sxp{} is omitted for width; its per-backbone values at $K=64$ are in Table~\ref{tab:k64}.}
\label{tab:perbb}
\end{table}

\section{Against Prune-then-Merge}
\label{app:ptm}

Table~\ref{tab:ptm} places the published ladder beside our sweep, sorted so a reader can compare at equal kept budget by reading across. The two pooling families are the closest published analogue to a naive merge: they average adjacent patches along a row or over a $2\times2$ block, which makes them the maximal-geometry fusion operators in our vocabulary, and they are the worst-performing family in their own tables. That is independent corroboration of the \gpen{}, obtained by a different team on a different implementation and on coordinates correct by construction.

\begin{table}[h]
\centering\footnotesize
\setlength{\tabcolsep}{3.2pt}
\begin{tabular}{l r r @{\hspace{6pt}} l r r}
\toprule
\multicolumn{3}{c}{ColQwen2.5} & \multicolumn{3}{c}{ColNomic}\\
\cmidrule(lr){1-3}\cmidrule(lr){4-6}
Method & Kept & $\rho$ & Method & Kept & $\rho$\\
\midrule
DocPruner  & 66 & 100.2 & DocPruner  & 57 & 100.5\\
SemClus.\ r2 & 50 & 97.2 & SemClus.\ r2 & 50 & 96.9\\
\ptm{} mf2 & 48 & 98.2 & \ptm{} mf2 & 38 & 97.4\\
SemClus.\ r4 & 25 & 94.1 & SemClus.\ r4 & 25 & 91.0\\
\ptm{} mf4 & 24 & 92.2 & \ptm{} mf4 & 25 & 91.0\\
1D-Pool r4 & 25 & 74.4 & 1D-Pool r4 & 25 & 72.2\\
2D-Pool r4 & 25 & 74.6 & 2D-Pool r4 & 25 & 66.1\\
SemClus.\ r9 & 11 & 89.2 & SemClus.\ r9 & 11 & 86.7\\
Random & 10 & 70.3 & Random & 10 & 80.8\\
SemClus.\ r16 & 6 & 84.5 & SemClus.\ r16 & 6 & 78.7\\
SemClus.\ r25 & 4 & 78.8 & SemClus.\ r25 & 4 & 77.0\\
\midrule
\sage{} & 30 & 98.1 & \sage{} & 30 & 96.5\\
\sage{} & 25 & 96.8 & \sage{} & 25 & 95.7\\
\sage{} & 20 & 97.2 & \sage{} & 20 & 94.8\\
\sage{} & 15 & 95.8 & \sage{} & 15 & 94.4\\
\sage{} & 10 & 94.2 & \sage{} & 10 & 92.9\\
\sage{} & 5 & 91.5 & \sage{} & 5 & 88.5\\
\bottomrule
\end{tabular}
\caption{ViDoRe v2 retention (\%) against the Prune-then-Merge method set on the two backbones where the comparison is favourable. ``Kept'' is $100 - \text{prune}\%$, so rows are comparable vertically at equal budget.}
\label{tab:ptm}
\end{table}

On Jina-v4 the ladder is above ours across most of the range: \ptm{} at 25\% kept retains 97.9\% against our 93.9\%, and SemCluster at 11\% retains 96.8\% against our 90.4\% at 10\%. The ordering flips only at the extreme, where SemCluster r25 at 4\% retains 88.9\% against \sage{}'s 90.0\% at 5\%, a margin inside the tie band, so the honest reading of that cell is a tie at the point where their ladder stops. Out of distribution, restricted to the nine languages they publish and with our averages recomputed over the same splits, the picture is a draw at moderate budgets and a win in the aggressive regime, and no published variant reports a 5\% point at all, where \sage{} holds 87.0 to 93.6\%.

\section{Per-Split Out-of-Distribution Margin}
\begin{figure}[h]
\centering
\includegraphics[width=\linewidth]{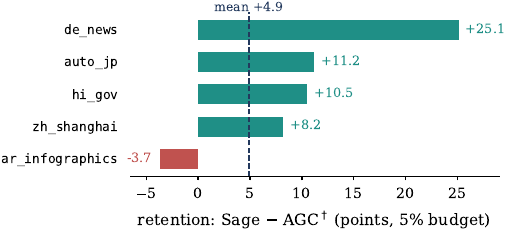}
\caption{Per-split advantage over the reproduced \agc{} at the 5\% budget, in retention points. The five largest absolute differences out of fifteen splits are shown; the dashed line is the mean over all fifteen. The advantage concentrates on dense, non-Latin and scanned layouts, the material furthest from any training distribution.}
\label{fig:ood}
\end{figure}

Figure~\ref{fig:ood} breaks down the out-of-distribution margin of \sage{} over our reproduced \agc{} at the 5\% budget, split by split. The mean gain over the fifteen JinaVDR splits is +4.9 points, but it is driven by a few splits: German news scans (+25.1), Japanese automotive manuals (+11.2), Hindi government documents (+10.5) and Shanghai documents (+8.2). The largest loss is on Arabic infographics ($-$3.7), where layout carries more of the content than text density. The gains thus concentrate on dense, scanned and non-Latin text pages, the material furthest from the training distribution of either method.
\label{app:oodsplits}

\section{The \intcorpus{} Deployment Corpus}
\label{app:reversal}

\begin{figure}[h]
\centering
\includegraphics[width=\linewidth]{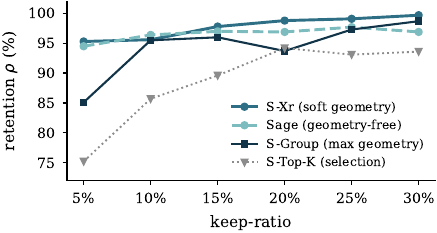}
\caption{The \intcorpus{} corpus, ColPali backbone, 50 queries over 70 pages, retention against a native nDCG@5 of 0.685 (Recall@1 0.740, Recall@5 0.860, MRR 0.795). The soft-geometry operator is best at five of six budgets and the maximal-geometry one overtakes \sage{} at 30\%, unlike the ordering on ViDoRe v2 and JinaVDR under the same signal, operators and budgets. Both $k$-means operators stay above selection at every budget.}
\label{fig:reversal}
\end{figure}

We built the benchmark on the document types %
our assistant serves and wrote its queries ourselves, around a synthetic patient persona, so that realistic prevention-pathway questions could be asked without touching any real record. Every file is normalised to one PNG per page at 150 DPI before encoding, so a single-page flyer and a 46-page booklet enter the index by the same path. Each of the 50 queries carries a graded relevance list over pages (3 directly answers, 2 substantially relevant, 1 marginally relevant), a gold answer, a list of facts the answer must include, declared hard negatives, and metadata recording difficulty, hop count and required reasoning. Two properties make the benchmark more demanding than its size suggests: the graded judgements exercise nDCG@5 fully rather than degenerating to a binary metric, and the hard negatives mean the corpus contains, by construction, pages that a bag-of-visual-features retriever should be tempted by.

The index shrinks from 18.47\,MB to 1.87\,MB at the 10\% budget and 0.93\,MB at 5\%, with serialised sizes matching the analytical model to three digits. \sgroup{}, which deletes, falls just below selection at the 20\% budget (93.7 against 94.2\%), inside the tie band. A reliable measure of query latency on this data needs a larger corpus from the same deployment, since on 70 pages the per-document loop overhead dominates the \maxsim{} cost.

\section{Analytical Cost Model}
\label{app:flops}

For a page of $N$ patches, backbone hidden size $h$, $L$ layers, FFN width $d_{ff}$, embedding dimension $D$, predictor hidden width $h_{\text{hid}}$, budget $K$, profile bank of $M$ tokens, $n_{\text{init}}$ restarts and $T$ Lloyd iterations per restart, the suite charges the stages as
\begin{align*}
\text{[1]} &: L\big(8Nh^2 + 4N^2h + 4Nhd_{ff}\big)\\
\text{[2]} &: N\big(4Dh_{\text{hid}} + c\,h_{\text{hid}}\big)\\
\text{[3a]} &: 2NMD \quad (\sgroup{}, \sxr{})\\
\text{[3b]} &: 2NKd + n_{\text{init}}T(2NKd + 2Nd)\\
\text{[3c]} &: 2N^2(M+2) \quad (\sgroup{})\\
\text{[4]} &: 2N_qKD + N_qK
\end{align*}
where [3a] is the profile projection, [3b] the $k$-means in dimension $d$, [3c] \sgroup{}'s adjacency construction, and $c$ the per-element cost of the two element-wise operations. Stage [3b] is instantiated with $d = D$ for \sage{}, $d = D+2$ for \sxp{} and $d = M+2$ for \sxr{}, which pays [3a] first; on ColPali that is 128, 130 and 2045 dimensions, so \sxr{} clusters in a space sixteen times wider than \sage{} at the same $N$ and $K$. The dominant compression-stage cost is not the clustering but \sgroup{}'s adjacency construction: on ColPali at $N=1030$, [3c] is $4.3\times10^{9}$ FLOPs per page against $5.4\times10^{8}$ for [3a], and it is paid once per page whatever the budget. The accounting is deliberately asymmetric between methods, since \agc{} is charged for encoding $N{+}K$ tokens, having appended learned universal query tokens to the input, and nothing at stage [2], since its salience reuses attention already computed inside the model. GPU and CPU counts are reported separately, because equal FLOP counts on the two devices do not correspond to equal execution times, and within a stage the two are combined as a maximum rather than a sum so that a CPU-bound clustering stage is not charged as if it stalled the GPU.

\section{Hyperparameters}
\label{app:hparams}

Table~\ref{tab:hparams} lists every hyperparameter of Blocks~2 and~3. All
values are shared across backbones, budgets and splits.

\begin{table}[h]
\centering\footnotesize
\setlength{\tabcolsep}{4pt}
\begin{tabular}{@{}l l @{\hspace{12pt}} l l@{}}
\toprule
\multicolumn{4}{@{}l}{\emph{Block 2: salience predictor}}\\
$\tau$ & 0.05 & $h_{\text{hid}}$ & 256\\
$m$ & 0.1 & $\lambda$ & 0.5\\
$|\mathcal{P}|$ & 256 per page & optimiser & AdamW\\
learning rate & $10^{-3}$, cosine & weight decay & $10^{-4}$\\
epochs & 60 & batch & 8 \\
\midrule
\multicolumn{4}{@{}l}{\emph{Block 3: operators}}\\
$\varepsilon_w$ & $10^{-4}$ & probe queries & 64\\
$\varepsilon_{\text{pos}}$ & 2 & $\varepsilon_{\text{prof}}$ & 30th pct.\\
$\tau_f$ & 0.1 & $\beta$ & 1\\
$n_{\text{init}}$ & 3 & $T_{\max}$ & 300\\
\bottomrule
\end{tabular}
\caption{Hyperparameters, fixed once for all backbones, budgets and splits.}
\label{tab:hparams}
\end{table}
\section{Predictor Architecture Search}
\label{app:predictor}

\begin{figure}[h]
\centering
\includegraphics[width=\linewidth]{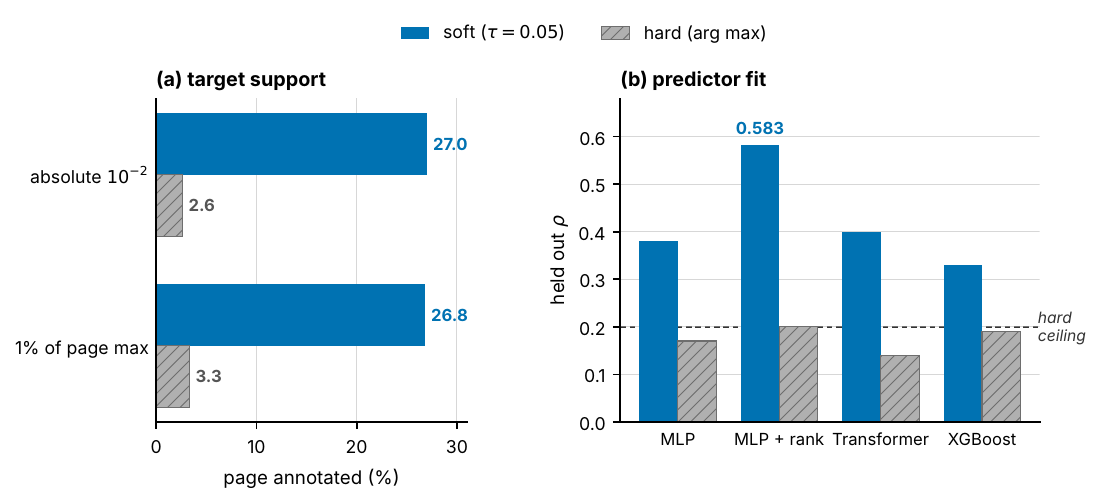}
\caption{The target choice over the whole pool. (a) Share of a page each target annotates. (b) Held-out intra-document Spearman $\rho$ of four regressors on each target, ColPali.}
\label{fig:signal}
\end{figure}

Figure~\ref{fig:signal} summarises the target choice over the whole pool. Seven regressors were trained per target, three neural architectures across two loss regimes and gradient-boosted trees, selected on held-out intra-document Spearman $\rho$ over a 1500-page test split (Table~\ref{tab:predictor}). Three readings come out of it. The ranking term of \eqref{eq:loss} is the most valuable ingredient in the grid, lifting the shallow MLP from 0.386 to 0.583 on the soft target, a gain larger than any architectural difference; what Block~3 consumes is largely the intra-document order of salience, and optimising that order directly is worth more than a better fit to its magnitude. Capacity buys nothing: the dense MLP matches the shallow one to within 0.004, and the contextual Transformer, which lets patches attend to each other and which we expected to help since salience is a page-level property, is worse at about ten times the training cost. One reading of that is that \maxsim{} salience is substantially decodable from the patch embedding alone, which is what makes the predictor pointwise, batchable and independent of page length. Tree ensembles underperform on the soft target despite being competitive on the hard one, consistent with the soft target rewarding a smooth ordered decision surface over axis-aligned splits.

\begin{table}[h]
\centering\footnotesize
\setlength{\tabcolsep}{4pt}
\begin{tabular}{l r r r r}
\toprule
 & \multicolumn{2}{c}{hard target} & \multicolumn{2}{c}{soft target}\\
\cmidrule(lr){2-3}\cmidrule(lr){4-5}
Regressor & $\rho$ & train (s) & $\rho$ & train (s)\\
\midrule
MLP shallow          & 0.166 & 270 & 0.386 & 272\\
MLP shallow + rank   & 0.189 & 327 & \best{0.583} & 333\\
MLP dense            & 0.163 & 324 & 0.382 & 331\\
MLP dense + rank     & 0.192 & 374 & 0.579 & 377\\
Transformer          & 0.132 & 3298 & 0.399 & 3295\\
Transformer + rank   & 0.105 & 3295 & 0.523 & 3300\\
XGBoost              & 0.168 & 231 & 0.333 & 315\\
\bottomrule
\end{tabular}
\caption{Salience-predictor search on ColPali. $\rho$ is the mean intra-document Spearman correlation on held-out pages, training time on a single T4. The retained model reaches $\rho = 0.636 \pm 0.168$ on the 2048-dimensional backbone, whose richer embeddings make the target easier to decode.}
\label{tab:predictor}
\end{table}

\section{Training-Free Signals}
\label{app:trainfree}

The factorisation makes a second family of ablations well posed: hold Block~3 fixed and swap Block~2 for a signal that costs no training at all. OmniSelect \citep{yang2026omniselect} allocates a token budget adaptively across groups for omni-modal LLM inference; its allocation transposes to index compression even though its query-conditioned signal does not. We ran four transpositions of its offline machinery at $K=64$ on the four ViDoRe v2 splits, all query-agnostic and none trained (Table~\ref{tab:trainfree}). Three readings follow. Redundancy alone is close to useless as a signal: the direct Bottom-K transposition collapses to 28.1\%, which says that ``how redundant is this patch'' and ``will \maxsim{} ever select it'' are nearly independent questions, since a page number, a logo and a decorative rule are all maximally non-redundant and none will ever be matched. Adaptive allocation rescues it, jumping 57 points to 85.5\%, and what does the work is not the signal but the structure imposed around it, because grouping guarantees that every distinct region is represented by something. The free profile signal with plain selection sits below that despite being query-aware, so a better signal in a worse operator loses to a weaker signal in a better one. Finally, the \texttt{omni\_select}/\texttt{omni\_merge} pair is the cleanest selection-versus-fusion comparison in this work, identical in grouping, threshold, adaptive allocation, mean budget and absence of training, differing only in whether a group contributes one of its members or its centroid.

\begin{table}[h]
\centering\footnotesize
\setlength{\tabcolsep}{4pt}
\begin{tabular}{l l r}
\toprule
Baseline & 2nd stage & $\rho_{64}$ (\%)\\
\midrule
\texttt{bottomk\_red} & select & 28.1\\
\texttt{profile\_sel} & select & 62.2\\
\texttt{omni\_select} & select & 85.5\\
\texttt{omni\_merge}  & merge  & 91.1\\
\midrule
\sage{} (supervised)  & merge  & 98.1\\
\bottomrule
\end{tabular}
\caption{Training-free signals at $K=64$, mean retention over the four ViDoRe v2 splits, ColQwen2.5-VL. All five rows come from one ablation campaign, so the comparison between them is internally controlled; the \sage{} row is that campaign's supervised reference and does not coincide with any cell of Table~\ref{tab:k64}.}
\label{tab:trainfree}
\end{table}

\section{Why Weighted $k$-Means}
\label{app:weight}

Replacing the weights of \eqref{eq:wkmeans} by uniform ones costs about two points of retention, because uniform $k$-means spends its budget in proportion to how many patches occupy a region, so a large block of near-identical background attracts as many centroids as a small cluster of \maxsim{}-critical patches. Two alternative clusterers were considered and rejected. Density-based grouping does not accept a target cluster count, whereas the task is defined by a budget, so hitting $K$ would require sweeping a neighbourhood radius per page, and its noise-point category has no meaning here since every patch must be represented by some output vector. Ward agglomerative merging is covered by the Prune-then-Merge comparison: competitive on quality but $O(N^2D + N^2\log N)$ against $O(NKDT)$, which on thousand-patch pages is the decisive difference. Block~3 wants a budget-native clusterer, and weighted $k$-means, parameterised by $K$ and directly weightable, is the natural one.

\section{Validating the GPU Port}
\label{app:gpu}

The port was validated on two levels, because agreement on either alone would not be conclusive. Partition agreement is moderate and expected to be, since $k$-means is non-convex and two implementations with different initialisation orders and floating-point reduction trees land in different local minima (ARI 0.50 to 0.54, NMI 0.78 to 0.88 across four budgets). The quantity that matters is end-to-end ranking quality, which differs by at most 0.007 nDCG@5 in either direction with no systematic sign, so the ported loop reaches a different but equally good optimum. Both implementations use three restarts, at most 300 Lloyd iterations and a tolerance of $10^{-4}$. The $\times25.7$ speed-up of the compression stage (1750 to 68\,ms, \S\ref{sec:r4}) is measured on the full ViDoRe campaign on an A100, where the batch saturates the device; on a 70-page corpus and a T4 it is only 1.26 to 1.72$\times$. The evaluation harness runs \sage{} through the CPU implementation and \sxr{} and \sxp{} through the port, so the operator rows of Table~\ref{tab:k64} are not produced by a single implementation, but the measured difference between the two is inside the tie band.

\end{document}